\documentclass[11pt,american,fleqn]{article}
\usepackage{newcent}

\usepackage[T1]{fontenc}
\usepackage[utf8]{inputenc}
\usepackage[a4paper]{geometry}
\usepackage{color}
\usepackage{babel}
\usepackage{amsmath}
\usepackage{amsthm}
\usepackage{setspace}
\usepackage{amssymb}
\usepackage{indentfirst}
\usepackage[numbers,sort&compress]{natbib}
\usepackage[bookmarks=true,bookmarksnumbered=false,bookmarksopen=false,
 breaklinks=true,pdfborder={0 0 0},pdfborderstyle={},backref=false,colorlinks=true,citecolor=blue,linkcolor=red,urlcolor=blue]
 {hyperref}

\makeatletter
\newcommand{\lyxaddress}[1]{
	\par {\raggedright #1
	\vspace{1.4em}
	\noindent\par}
}

\makeatother

\begin{document}
\title{Symplectic quantization of the \\ Reduced Podolsky Model on the null-plane}
\author{M. C. Bertin$^{1}$\thanks{mbertin@ufba.br},
R. Thibes$^{2,3}$\thanks{thibes@uesb.edu.br (corresponding author)}}
\maketitle

\lyxaddress{\begin{center}
$^{1}$Instituto de Física, Universidade Federal da Bahia \\  R. Barão
de Jeremoabo, s/n, Ondina, Salvador, Bahia, Brazil.\\
$^{2}$Departamento de Ciências Exatas e Naturais \\ Universidade Estadual
do Sudoeste da Bahia, Itapetinga, Bahia, Brazil.\\
$^{3}$Programa de Pós-Graduação em Física,\\
Universidade Federal da Bahia, Salvador, Bahia, Brazil.
\par\end{center}}
\begin{abstract}
We study the Reduced Podolsky Model, a first-derivative formulation of Podolsky's generalized electrodynamics with an auxiliary vector field, on the null-plane. We use the symplectic method of Faddeev and Jackiw, in the extended version of Barcelos-Neto and Wotzasek, with a few modifications. The fundamental 1-form is obtained directly from the boundary term of the action. Two restricting functions complete the constraint analysis, and the remaining degeneracy of the presymplectic 2-form  accounts for the $U(1)$ gauge symmetry. A single condition $A_{-}=0$, with suitable boundary conditions, removes the gauge degeneracy unfolding the five degrees of freedom of the model.
The inverse of the symplectic matrix gives the fundamental brackets, which decouple into a massless and a massive sector. We then construct the path integral with the measure given by the determinant of the symplectic matrix. This determinant is field independent and contains both the Faddeev--Popov factor of the null-plane gauge and a factor of the Senjanovic type. Integration over the momenta yields the Lagrangian path integral of the model, while integration over the auxiliary field recovers that of Podolsky's theory in the null-plane gauge.

\emph{Keywords:} Podolsky electrodynamics; Faddeev--Jackiw quantization; light-front dynamics; higher-derivative theories.
\end{abstract}

\section{Introduction}

Podolsky's generalized electrodynamics \cite{podolsky_1942,podolsky_kikuchi_1944}, related to the earlier proposal of Bopp \cite{bopp_1940}, extends Maxwell's theory by a second-order derivative term that preserves linearity, Lorentz invariance and $U(1)$ gauge symmetry, while introducing a massive mode besides the usual photon.
With an initial motivation of taming infinities emerging from point particle charge distributions, Bopp and Podolsky's original ideas have been
contextualized in the current view of modern quantum field theory and have been experiencing a renewed interest \cite{Ji:2019phv, bonin_debye_2020, oliveira_2020, bonin_generalized_2022, caro_path_2023, Cabral:2025xbw, Junior:2025xmq, Shala:2025qhc, Singh:2026iti}.
The presence of higher-derivatives enhances Feynman integrals convergence \cite{Ji:2019phv} while providing room for new gauge invariant massive modes which can be useful for extensions of the standard model \cite{Donoghue:2018lmc} or modified gravity theories \cite{Frizo:2022jyz, Raza:2024frc,  Maluf:2025yta, Bajardi:2026fwl}. 
The canonical structure of Podolsky's generalized electrodynamics was first analyzed by Galv\~ao and Pimentel \cite{galvao_pimentel_1988}, while its functional quantization has been approached by Barcelos-Neto, Galvão and Natividade in Ref. \cite{barcelos-neto_quantization_1991}.
The path-integral quantization of the theory coupled to fermions, in the generalized radiation and Lorenz gauges, has been carried out in Ref.~\cite{bufalo_path_2011}.

Higher-order derivative models have not always been well-regarded in field theory, as they can compromise essential aspects such as unitarity, causality, and predictability. These issues have been widely discussed, and such models are now used in several contexts; see Ref.~\cite{Thibes:2026zal} for a review.
Podolsky's theory has been studied in thermodynamic equilibrium, both concerning its implications for the Stefan--Boltzmann law \cite{bonin_stefan_2010} and its quantization in the Matsubara--Fradkin formalism \cite{bonin_matsubara_2011}. Its mass generation by the Higgs mechanism and by Debye screening has been compared in Ref.~\cite{bonin_debye_2020}. The Faddeev--Jackiw method has been applied to the original model, in the Ostrogradsky formulation and in the generalized Coulomb gauge, by Bufalo and Pimentel \cite{bufalo_higher-derivative_2014}, who have additionally derived the transition amplitude of its non-Abelian extension with the BFV method. Podolsky's theory is also related to Stueckelberg electrodynamics: generalized Stueckelberg and Higgs gauge theories, in which the Podolsky mass appears, were introduced in Ref.~\cite{bonin_generalized_2022}, and the path-integral quantization of generalized Stueckelberg electrodynamics by the Faddeev--Jackiw approach can be seen in Ref.~\cite{caro_path_2023}.  A recent application to QED plasmas, with the emergence of soliton configurations, was discussed in Ref.~\cite{Singh:2026iti}.

The higher-derivative character of the theory can be traded for an auxiliary vector field $B_{\mu}$. In the reduced-order formulation proposed in Ref.~\cite{thibes_reduced_order_2017}, the Lagrangian contains only first derivatives. The massive mode is carried by $B_{\mu}$, and the massless one by the combination $A_{\mu}-a^{2}B_{\mu}$. The equivalence with the original model holds at the classical level and, for the correlation functions of $A_{\mu}$, also at the quantum level.
In this formulation, the ordinary radiation and Lorenz gauges suffice, since $B_{\mu}$ is gauge invariant. This formulation was coupled to a charged scalar field in Ref.~\cite{oliveira_2020}, where its energy-momentum tensor was obtained in light-front coordinates within a Lagrangian approach.
The symplectic quantization of the reduced model in instant form was carried out by Nogueira, Palechor and Ferrari \cite{nogueira_reduction_2019}, who showed that the symplectic matrix separates naturally into a regular Proca block and a singular Maxwell block, and that, in the generalized Coulomb gauge, the path integral reproduces that of the original Ostrogradsky formulation.

Null-plane dynamics, in which $x^{+}=(x^{0}+x^{3})/\sqrt{2}$ plays the role of the evolution parameter, is one of the forms of relativistic dynamics introduced by Dirac \cite{dirac_forms_1949,bakker_forms_2001}.
This form leads to the light-front quantization framework \cite{Brodsky:1997de, Bakker:2013cea}, which is widely used in hadron physics
\cite{Arifi:2023uqc, Pandya:2024qoj, Marinho:2026auy, Wu:2026mps}, including the holographic QCD approach \cite{Brodsky:2014yha}.
Since the hypersurfaces of constant $x^{+}$ are characteristics, the constraint structure of a field theory differs considerably from the instant-form one. For the original Podolsky model this structure was obtained in Ref.~\cite{bertin_canonical_2011}, in the generalized radiation gauge, and the null-plane gauge was extended to this model in Ref.~\cite{bertin_nullplane_gauge_2010}. The reduced-order model was studied with the Dirac--Bergmann algorithm \cite{dirac_generalized_1950,anderson_constraints_1951} in Ref.~\cite{bertin_reduced-order_2024}, where a first-class sector generating the gauge symmetry coexists with a large second-class sector.

In this paper we extend the symplectic analysis of the reduced-order model to the null-plane. We use the symplectic method of Faddeev and Jackiw \cite{faddeev_hamiltonian_1988}, as complemented by Barcelos-Neto and Wotzasek \cite{barcelos-neto_faddeev-jackiw_1992}. The method works directly with the presymplectic 2-form, without classifying constraints into first and second class. We find that two restriction functions complete the constraint analysis, that the remaining degeneracy of the presymplectic matrix is precisely the $U(1)$ gauge symmetry, and that the single null-plane condition $A_{-}=0$, supplemented by suitable boundary conditions, renders it invertible. As in the instant-form analysis of Ref.~\cite{thibes_reduced_order_2017}, no condition on $B_{\mu}$ and no generalized gauge are needed.

The inverse of the symplectic matrix gives the fundamental brackets. They separate the two massless modes, carried by a gauge-field combination with Maxwell brackets, from the three massive ones, and this separation also holds for the field equations. We then construct the functional integral, with the measure determined by the determinant of the symplectic matrix \cite{toms_faddeev-jackiw_2015}. We show that this measure contains both the Faddeev--Popov factor of the null-plane gauge and a factor of the Senjanovic type. Finally, we integrate over $B_{\mu}$ and recover the path integral of Podolsky's theory in the null-plane gauge, so that both formulations have the same correlation functions of $A_{\mu}$.

The paper is organized as follows. Section~\ref{sec:model} presents the model. In Sec.~\ref{sec:symplectic} we construct the presymplectic structure, and in Sec.~\ref{sec:constraints} we obtain the constraints. The canonical equations are derived in Sec.~\ref{sec:equations}, the gauge is fixed and the fundamental brackets are obtained in Sec.~\ref{sec:gauge}, and Sec.~\ref{sec:pathintegral} is devoted to the path-integral quantization. The equivalence with Podolsky's theory is shown in Sec.~\ref{sec:equivalence}. Section~\ref{sec:final} contains our final remarks.

\section{The model}\label{sec:model}

The Reduced Podolsky Model, proposed in Ref.~\cite{thibes_reduced_order_2017}, has the Lagrangian density
\begin{equation}
L\equiv-\frac{1}{4}F_{\mu\nu}F^{\mu\nu}-\frac{a^{2}}{2}B_{\mu}B^{\mu}+\frac{a^{2}}{2}G_{\mu\nu}F^{\mu\nu},\label{eq:1.1}
\end{equation}
where $F_{\mu\nu}\equiv\partial_{\mu}A_{\nu}-\partial_{\nu}A_{\mu}$
are the components of the Maxwell tensor, with $A_{\mu}$ denoting
the electromagnetic field. The field $B_{\mu}$ is a massive auxiliary vector field, with $G_{\mu\nu}\equiv\partial_{\mu}B_{\nu}-\partial_{\nu}B_{\mu}$. As shown in Ref. \cite{thibes_reduced_order_2017} (see also \cite{bertin_reduced-order_2024}), the field equations
\begin{subequations}\label{eq:1.2}
\begin{gather}
\partial_{\mu}F^{\mu\nu}-a^{2}\partial_{\mu}G^{\mu\nu}=0,\label{eq:02a}\\
\partial_{\mu}F^{\mu\nu}+B^{\nu}=0,\label{eq:02b}
\end{gather}
\end{subequations}
are equivalent to that of Podolsky's theory,
\begin{gather}
\left(1+a^{2}\square\right)\partial_{\nu}F^{\nu\mu}=0,\label{eq:1.4}
\end{gather}
with $B^{\nu}=-\partial_{\mu}F^{\mu\nu}$. As a consequence, $B^{\mu}$ satisfies the Klein--Gordon equation
\begin{equation}
\left(1+a^{2}\square\right)B^{\mu}=0.\label{eq:1.5}
\end{equation}
Equation (\ref{eq:02b}) also implies $\partial_{\mu}B^{\mu}=0$. Equation (\ref{eq:02a}) is Maxwell's equation for the combination $A_{\mu}-a^{2}B_{\mu}$, which carries the massless mode.

The system \eqref{eq:1.2} is underdetermined, because \eqref{eq:1.1} is invariant under the gauge transformations
\begin{equation}\label{a}
    \delta A_\mu = \partial_\mu \Lambda \,, \quad \delta B_\mu = 0 \,.
\end{equation}

\section{The presymplectic structure}\label{sec:symplectic}

The symplectic formalism starts from a fundamental 1-form $\theta_{0}$, whose exterior derivative defines the presymplectic 2-form $\omega_{0}\equiv\delta\theta_{0}$. We follow the formalism of Faddeev and Jackiw \cite{faddeev_hamiltonian_1988}, with the modifications of Barcelos-Neto and Wotzasek \cite{barcelos-neto_faddeev-jackiw_1992}. In that approach the Lagrangian is first written as a form linear in the velocities, and $\theta_{0}$ is read off from it. Here we avoid this step and obtain $\theta_{0}$ directly from the covariant phase-space construction of Lee and Wald \cite{lee_local_1990}, that is, from the first-order variation of the action $S\equiv \int L\,d^{4}x$. When the field equations (\ref{eq:1.2}) are imposed, $\delta S$ reduces to the boundary term
\begin{equation}
\delta S_{\textnormal{boundary}}=\int_{\Omega}d^{4}x\,\partial_{\mu}\left[\left(a^{2}G^{\mu\nu}-F^{\mu\nu}\right)\delta A_{\nu}+a^{2}F^{\mu\nu}\delta B_{\nu}-H_{\thinspace\thinspace\gamma}^{\mu}\delta x^{\gamma}\right],\label{eq:1.6-1}
\end{equation}
where
\begin{equation}
H_{\thinspace\thinspace\gamma}^{\mu}\equiv\left(a^{2}G^{\mu\nu}-F^{\mu\nu}\right)\partial_{\gamma}A_{\nu}+a^{2}F^{\mu\nu}\partial_{\gamma}B_{\nu}-\delta_{\gamma}^{\mu}L\label{eq:1.7}
\end{equation}
is the canonical energy-momentum tensor density.

In null-plane dynamics, we foliate space-time with characteristic 3-surfaces
$\Sigma$ of constant $\tau\equiv x^{+}=\frac{1}{\sqrt{2}}\left(x^{0}+x^{3}\right)$.
The natural coordinates are the null-plane coordinates $\left(x^{+},x^{-},x^{i}\right)$,
with $i=1,2$, such that $x^{-}\equiv\frac{1}{\sqrt{2}}\left(x^{0}-x^{3}\right)$,
while $x^{i}$ denotes the remaining Cartesian coordinates $x^{1}$
and $x^{2}$. The metric components are
\begin{equation}
\eta\equiv\left(\begin{array}{ccc}
0 & 1 & 0_{2\times2}\\
1 & 0 & 0_{2\times2}\\
0_{2\times2} & 0_{2\times2} & -1_{2\times2}
\end{array}\right).\label{eq:1.8}
\end{equation}
Thus, a contravariant $+\left(-\right)$ component is equal to
its $-\left(+\right)$ covariant component, while the $i$ components gain a
negative sign when raised or lowered.

Decomposing the first variation $\delta S$ in null-plane coordinates, we obtain
\begin{equation}
\delta S_{\textnormal{boundary}}=\int d\tau\frac{d}{d\tau}\Bigl\{ \int_{\Sigma}d^{3}x\,\bigl[\left(a^{2}G^{+\nu}-F^{+\nu}\right)\delta A_{\nu} +a^{2}F^{+\nu}\delta B_{\nu}\bigr]-H\delta\tau\Bigr\},\label{eq:1.9}
\end{equation}
where the Hamiltonian function is
\begin{align}
H=\int_{\Sigma}d^{3}x\,\Bigl[\left(F^{\mu+}-a^{2}G^{\mu+}\right)\partial_{\tau}A_{\mu}+a^{2}F^{+\mu}\partial_{\tau}B_{\mu}-L\Bigr].\label{eq:1.10}
\end{align}
We assume that the fields obey suitable boundary conditions and that no energy-momentum flux crosses $\partial\Sigma$, so that the corresponding boundary terms on $\partial\Sigma$ do not appear in \eqref{eq:1.9}. Here and below, $\partial_{\tau}$ denotes differentiation with respect to
the null-plane time $\tau=x^{+}$. To further simplify the notation, we include
$\Sigma$ integrals in the summation convention. This convention allows
us to suppress the three-dimensional integrals without ambiguity.
Then, (\ref{eq:1.9}) may be written as
\begin{equation}
\delta S=\int d\tau\,\frac{d\theta_{C}}{d\tau},  \qquad \theta_{C} \equiv\left(a^{2}G^{+\nu}-F^{+\nu}\right)\delta A_{\nu}+a^{2}F^{+\nu}\delta B_{\nu}-H\delta\tau.\label{eq:1.11}
\end{equation}

The 1-form $\theta_{C}$ is the Poincaré--Cartan 1-form, also associated with Carathéodory \cite{caratheodory_calculus_1999}.
 It is a 1-form in an extended phase space that
includes $\tau$ as a dynamical variable. We may also define the fundamental 1-form
\begin{align}
\theta_{0} & \equiv\left(a^{2}G^{+\nu}-F^{+\nu}\right)\delta A_{\nu}+a^{2}F^{+\nu}\delta B_{\nu}.\label{eq:1.12}
\end{align}
Precisely, $\theta_{0}$ is a 1-form on the configuration space $Q$ of the fields $q_{a}\equiv\left(A_{\mu},B_{\mu}\right)$, with eight components at each point of $\Sigma$. The variations $\delta q_{a}\equiv\left(\delta A_{\mu},\delta B_{\mu}\right)$ form a basis of 1-forms on $Q$. To identify the phase space, we write $\theta_{0}=\Theta^{a}\delta q_{a}$ and consider the Hessian matrix $W^{ab}\equiv\partial\Theta^{a}/\partial(\partial_{\tau}q_{b})$.
If $\det W=0$, as indeed follows from (\ref{eq:1.12}), some coefficients $\Theta$ do not depend on $\partial_{\tau}q$ and cannot be defined as canonical conjugate momenta. This is the case of $\Theta_{A}^{+}$ and $\Theta_{B}^{+}$, which vanish identically, and of $\Theta_{A}^{i}$ and $\Theta_{B}^{i}$, which are functions of the fields $q_{a}$ and of their derivatives on $\Sigma$. However,
\begin{subequations}\label{eq:1.13}
\begin{align}
\Theta_{A}^{-} & =a^{2}G^{+-}-F^{+-}\equiv p^{-},\label{eq:1.13a}\\
\Theta_{B}^{-} & =a^{2}F^{+-}\equiv\pi^{-},\label{eq:1.13b}
\end{align}
\end{subequations}
are legitimate canonical conjugate momenta of the
fields $\left(A_{-},B_{-}\right)$, allowing us to rewrite (\ref{eq:1.12}) as
\begin{equation}
\theta_{0}=p^{-}\delta A_{-}+\pi^{-}\delta B_{-}+\left(a^{2}G_{i-}-F_{i-}\right)\delta A_{i}+a^{2}F_{i-}\delta B_{i}.\label{eq:1.15}
\end{equation}
From (\ref{eq:1.15}), we define the presymplectic 2-form $\omega_{0}\equiv\delta\theta_{0}$,
where $\delta$ denotes the exterior derivative on the space of fields. In this case,
\begin{align}
\omega_{0} & =-\delta A_{-}\wedge\delta p^{-}-\partial_{j}\delta A_{-}\wedge\delta A_{j}+a^{2}\partial_{j}\delta A_{-}\wedge\delta B_{j}\nonumber \\
 & \phantom{=}-\delta B_{-}\wedge\delta\pi^{-}+a^{2}\partial_{j}\delta B_{-}\wedge\delta A_{j}\nonumber \\
 & \phantom{=}+\delta_{j}^{i}\partial_{-}\delta A_{i}\wedge\delta A_{j}-2a^{2}\delta_{j}^{i}\partial_{-}\delta A_{i}\wedge\delta B_{j},\label{eq:1.16}
\end{align}
where $\wedge$ represents the exterior product. Recall that an integral
over $\Sigma$ is implicit, and that the derivative operators act on
the first factor of the product.

The phase space $M_{0}$ is a presymplectic space with coordinates
\begin{equation}
\xi^{I}\equiv\left(A_{-},B_{-},p^{-},\pi^{-},A_{i},B_{i},A_{+},B_{+}\right).\label{eq:xi0}
\end{equation}
From (\ref{eq:1.16}), considering the ordering in \eqref{eq:xi0}, we obtain the presymplectic matrix\footnote{Throughout this work, a superscript $T$ on a block matrix denotes the
ordinary transpose of its discrete components, at fixed arguments. For
a distributional kernel $M_{ij}(x,y)$, the complete transpose is defined
by
\begin{equation*}
\left(M(x,y)^{T}\right)_{ij}\equiv M_{ji}(y,x).
\label{eq:transpose-convention}
\end{equation*}}
\begin{equation}
\Omega_{0}\left(x,y\right)\equiv\left(\begin{array}{cccc}
0_{2\times2} & -1_{2\times2} & A_{2\times4} & 0_{2\times2}\\
1_{2\times2} & 0_{2\times2} & 0_{2\times4} & 0_{2\times2}\\
A_{4\times2}^{T} & 0_{4\times2} & B_{4\times4} & 0_{4\times2}\\
0_{2\times2} & 0_{2\times2} & 0_{2\times4} & 0_{2\times2}
\end{array}\right)_{x}\delta^{3}\left(x-y\right),\label{eq:1.17}
\end{equation}
where\begin{subequations}\label{eq:1.18}
\begin{align}
A_{2\times4}\left(x\right) & \equiv\left(\begin{array}{cc}
\partial_{j}^{x} & -a^{2}\partial_{j}^{x}\\
-a^{2}\partial_{j}^{x} & 0_{1\times2}
\end{array}\right),\thinspace\thinspace\thinspace\thinspace\thinspace\thinspace\partial_{j}\equiv\left(\begin{array}{cc}
\partial_{1} & \partial_{2}\end{array}\right),\label{eq:1.18a}\\
B_{4\times4}\left(x\right) & \equiv\left(\begin{array}{cc}
-2\,1_{2\times2}\partial_{-}^{x} & 2a^{2}1_{2\times2}\partial_{-}^{x}\\
2a^{2}1_{2\times2}\partial_{-}^{x} & 0_{2\times2}
\end{array}\right).\label{eq:1.18b}
\end{align}
\end{subequations}
Since $\det\Omega_{0}=0$, the presymplectic 2-form (\ref{eq:1.16})
is degenerate. This degeneracy characterizes the constrained nature
of the system.

\section{Constraints}\label{sec:constraints}

Let $X$ be a vector field in the kernel of $\omega_{0}$, that is, $i_{X}\omega_{0}=0$. The dynamical equations of the system are derived
from
\begin{equation}
\delta H_{c}=-i_{\Delta}\omega_{0},\label{eq:3.1}
\end{equation}
where $\Delta$ is the evolution vector field
\begin{equation}
\Delta=\frac{d\xi^{I}}{d\tau}\frac{\delta}{\delta\xi^{I}} + \partial_\tau,\label{eq:3.2}
\end{equation}
and $H_{c}$ is the canonical Hamiltonian, introduced below.
If $i_{X}\omega_{0}=0$, then $i_{X}i_{\Delta}\omega_{0}=-i_{\Delta}i_{X}\omega_{0}=0$, and therefore $i_{X}\delta H_{c}=0$. If $X^{I}$ are the components of $X$,
this equation becomes
\begin{equation}
XH_{c}=X^{I}\frac{\delta H_{c}}{\delta\xi^{I}}=0\,.\label{eq:3.3}
\end{equation}
Each null vector of the presymplectic matrix therefore imposes a constraint on the phase space, unless $XH_{c}$ vanishes identically.

The canonical Hamiltonian $H_{c}$ is built from $H$
with the phase space coordinates $\xi^{I}$,
using Eqs. (\ref{eq:1.13}). Thus, we have
\begin{align}
    H_c	&=-\frac{1}{2a^{4}}\left(\pi^{-}\right)^{2}-\frac{1}{a^{2}}\pi^{-}p^{-} \nonumber \\
	&\phantom{=}-\left(\partial_{-}p^{-}+\partial_{i}F_{-i}-a^{2}\partial_{i}G_{-i}\right)A_{+}  
	 -\left(\partial_{-}\pi^{-}-a^{2}\partial_{i}F_{-i}-a^{2}B_{-}\right)B_{+} \nonumber \\
	&\phantom{=}+\frac{1}{4}F_{ij}F^{ij}+\frac{a^{2}}{2}B_{i}B^{i}-\frac{a^{2}}{2}G_{ij}F^{ij}.
\end{align}
Two null vectors of $\omega_{0}$ are
\begin{equation}
X_{A}\equiv\frac{\delta}{\delta A_{+}},\thinspace\thinspace\thinspace\thinspace\thinspace X_{B}\equiv\frac{\delta}{\delta B_{+}},\label{eq:3.5}
\end{equation}
which yield the following constraints:
\begin{subequations}\label{eq:3.6}
\begin{align}
\phi_{1} & \equiv\partial_{-}p^{-}+\partial_{i}F_{-i}-a^{2}\partial_{i}G_{-i}=0,\\
\phi_{2} & \equiv\partial_{-}\pi^{-}-a^{2}\partial_{i}F_{-i}-a^{2}B_{-}=0.
\end{align}
\end{subequations}

The constraints $\phi_{a}=0$, with $a=1,2$, are implemented in phase
space by introducing two new variables $\lambda^{a}$ and redefining
the first-order fundamental 1-form
\begin{equation}
\theta_{1}\equiv\theta_{0}+\phi_{a}\delta\lambda^{a}.\label{eq:3.7}
\end{equation}
To include $\lambda^{a}$, we enlarge $M_{0}$ to $M_{1}$ and redefine the set \eqref{eq:xi0}. The extended variables
\begin{equation}
\xi^{I}\equiv\left(A_{-},B_{-},p^{-},\pi^{-},A_{i},B_{i},\lambda^{1},\lambda^{2},A_{+},B_{+}\right)\label{eq:xi1}
\end{equation}
now become coordinates on the phase space $M_{1}$. The corresponding presymplectic 2-form is given
by $\omega_{1}\equiv\delta\theta_{1}$, resulting in
\begin{equation}
\omega_{1} = \omega_{0}+\frac{\delta\phi_{a}}{\delta\xi^{I}}\thinspace\delta\xi^{I}\wedge\delta\lambda^{a}.\label{eq:3.8}
\end{equation}

The first-order presymplectic matrix is given by
\begin{equation}
\Omega_{1}\left(x,y\right)\equiv\left(\begin{array}{ccccc}
0_{2\times2} & -1_{2\times2} & A_{2\times4} & C_{2\times2} & 0_{2\times2}\\
1_{2\times2} & 0_{2\times2} & 0_{2\times4} & D_{2\times2} & 0_{2\times2}\\
A_{4\times2}^{T} & 0_{4\times2} & B_{4\times4} & E_{4\times2} & 0_{4\times2}\\
-C_{2\times2} & D_{2\times2} & -E_{2\times4}^{T} & 0_{2\times2} & 0_{2\times2}\\
0_{2\times2} & 0_{2\times2} & 0_{2\times4} & 0_{2\times2} & 0_{2\times2}
\end{array}\right)_{x}\delta^{3}\left(x-y\right),\label{eq:3.9}
\end{equation}
where
\begin{equation}
C_{2\times2}\left(x\right)\equiv-a^{2}\left(\begin{array}{cc}
\left(1/a^{2}\right)\nabla_{x}^{2} & -\nabla_{x}^{2}\\
-\nabla_{x}^{2} & 1
\end{array}\right),\thinspace\thinspace\thinspace\thinspace\thinspace D_{2\times2}\left(x\right)=-1_{2\times2}\partial_{-}^{x},\label{eq:3.10}
\end{equation}
and
\begin{equation}
E_{4\times2}\left(x\right)\equiv A_{4\times2}^{T}\left(x\right)\partial_{-}^{x}.\label{eq:3.11}
\end{equation}

The matrix $\Omega_{1}$ is still degenerate, with the trivial null
vectors (\ref{eq:3.5}). However, we should also check for additional
null vectors of $\Omega_{1}$, since they would lead to further
constraints. For this purpose, we consider the matrix
\[
\bar{\Omega}_{1}\equiv\left(\begin{array}{cccc}
0_{2\times2} & -1_{2\times2} & A_{2\times4} & C_{2\times2}\\
1_{2\times2} & 0_{2\times2} & 0_{2\times4} & D_{2\times2}\\
A_{4\times2}^{T} & 0_{4\times2} & B_{4\times4} & E_{4\times2}\\
-C_{2\times2} & D_{2\times2} & -E_{2\times4}^{T} & 0_{2\times2}
\end{array}\right),
\]
which represents the restriction of $\omega_{1}$ to the quotient
space $M_{1}/K$, where $K$ is the subspace of the variables $\left(A_{+},B_{+}\right)$.

For convenience, we define the matrices

\begin{align}
\Omega_{4\times4}&\equiv\left(\begin{array}{cc}
0_{2\times2} & -1_{2\times2}\\
1_{2\times2} & 0_{2\times2}
\end{array}\right), \ \ \ \ \ \ \ \ \ \ 
A_{4\times6}\equiv\left(\begin{array}{cc}
A_{2\times4} & C_{2\times2}\\
0_{2\times4} & D_{2\times2}
\end{array}\right), \nonumber \\
A_{6\times4}^{T}&\equiv\left(\begin{array}{cc}
A_{4\times2}^{T} & 0_{4\times2}\\
-C_{2\times2} & D_{2\times2}
\end{array}\right),  \ \ \ \ \ \ \ \ 
B_{6\times6}\equiv\left(\begin{array}{cc}
B_{4\times4} & E_{4\times2}\\
-E_{2\times4}^{T} & 0_{2\times2}
\end{array}\right),\label{eq:3.12}
\end{align}
and write
\begin{equation}
\bar{\Omega}_{1}\equiv\left(\begin{array}{cc}
\Omega_{4\times4} & A_{4\times6}\\
A_{6\times4}^{T} & B_{6\times6}
\end{array}\right).
\label{eq:3.13}
\end{equation}

Using the Schur formula, we have
\begin{equation}
\det\bar{\Omega}_{1}=\det\Omega_{4\times4}\det S_{6\times6},\thinspace\thinspace\thinspace\thinspace\thinspace\thinspace\thinspace\det\Omega_{4\times4}=1,
\label{eq:3.14}
\end{equation}
where
\begin{equation}
S_{6\times6}\equiv B_{6\times6}-A_{6\times4}^{T}\Omega_{4\times4}^{-1}A_{4\times6}=\left(\begin{array}{cc}
B_{4\times4} & 2E_{4\times2}\\
-2E_{2\times4}^{T} & \left\{ C,D\right\} _{2\times2}
\end{array}\right),
\label{eq:3.15}
\end{equation}
is Schur's complement of $\Omega_{4\times4}$ in $\bar{\Omega}_{1}$, and $\left\{ C,D\right\} $ is the anticommutator, which has the form
\begin{equation}
\left\{ C,D\right\} _{2\times2}=-2C_{2\times2}\partial_{-}.
\label{eq:3.16}
\end{equation}

Next, we calculate the determinant
\begin{equation}
\det S_{6\times6}=\det B_{4\times4}\det S_{2\times2},
\label{eq:3.17}
\end{equation}
where the relevant Schur's complement is
\begin{equation}
S_{2\times2}\equiv-2\partial_{-}C_{2\times2}+4E_{2\times4}^{T}B_{4\times4}^{-1}E_{4\times2}.
\label{eq:3.18}
\end{equation}
Let $1/\partial_{-}$ denote the Green function of the operator $\partial_{-}$ with appropriate boundary conditions on the hypersurfaces $x^{-}\rightarrow\pm\infty$. In this case,
\begin{equation}
B_{4\times4}^{-1}\left(x,y\right)=\left(\begin{array}{cc}
0_{2\times2} & 2a^{2}1_{2\times2}\\
2a^{2}1_{2\times2} & 2\,1_{2\times2}
\end{array}\right)\frac{1}{4a^{4}}\frac{1}{\partial_{-}^{x}}\delta^{3}\left(x-y\right).
\label{eq:3.19}
\end{equation}

After some algebra, we have
\begin{equation}
S_{2\times2}\left(x,y\right)=\left(\begin{array}{cc}
0 & 0\\
0 & 2a^{2}
\end{array}\right)\partial_{-}^{x}\delta^{3}\left(x-y\right).
\label{eq:3.23}
\end{equation}
Then, apart from overall constant factors, we find that
\begin{equation}
\det B_{4\times4}=\left(\det\partial_{-}\right)^{4},
\label{eq:3.24}
\end{equation}
while the first row and column of $S_{2\times2}$ vanish identically, so that
\begin{equation}
\det S_{2\times2}=0,\qquad\det\bar{\Omega}_{1}=0.
\label{eq:3.25}
\end{equation}
Since $S_{2\times2}$ has rank one, $\omega_{1}$ has a single additional family of null vectors, given by
\begin{equation}
X=\partial_{-}\Lambda\frac{\delta}{\delta A_{-}}+\partial_{i}\Lambda\frac{\delta}{\delta A_{i}}+\Lambda\frac{\delta}{\delta\lambda^{1}},
\label{eq:3.26}
\end{equation}
where $\Lambda$ is an arbitrary function on $\Sigma$. Its action on the coordinates, $\delta_{X}\xi^{I}\equiv i_{X}\delta\xi^{I}$, is given by
\begin{subequations}\label{eq:3.27}
\begin{gather}
\delta_{X}A_{-}=\partial_{-}\Lambda,\qquad\delta_{X}A_{i}=\partial_{i}\Lambda,\qquad\delta_{X}\lambda^{1}=\Lambda,\label{eq:3.27a}\\
\delta_{X}B_{\mu}=0,\qquad\delta_{X}p^{-}=\delta_{X}\pi^{-}=\delta_{X}\lambda^{2}=\delta_{X}A_{+}=0.\label{eq:3.27b}
\end{gather}
\end{subequations}
These correspond precisely to the transformation prescriptions for $A_{-}$, $A_{i}$ and $B_{\mu}$ in Eq.~{(\ref{a})}. The remaining component is carried by $\lambda^{1}$: if $\Lambda$ depends on $\tau$, then
\begin{equation}
\delta_{X}\left(A_{+}+\partial_{\tau}\lambda^{1}\right)=\partial_{\tau}\Lambda.\label{eq:3.28}
\end{equation}
As will be shown in Sec.~\ref{sec:equations} below, $A_{+}$ and $\lambda^{1}$ enter the field equations only through this combination, which is identified with the Lagrangian field $A_{+}$. Therefore, $X$ generates the gauge transformations (\ref{a}) for all components.

Since $F_{-i}$, $F_{ij}$, $B_{\mu}$, $p^{-}$ and $\pi^{-}$ are invariant, we have $XH_{c}=0$ identically. Hence $X$ leads to no new constraint: it reflects the gauge symmetry of the model, which must be removed by a gauge condition.

\section{Canonical equations}\label{sec:equations}
In this section, we obtain the canonical equations for a consistent null-plane evolution, compatible with the constraint structure.
At this point, as elaborated in the previous section, we have the presymplectic structure
\begin{align}
\omega_{1} & =\delta p^{-}\wedge\delta A_{-}+\delta\pi^{-}\wedge\delta B_{-}-\partial_{j}\delta A_{-}\wedge\delta A_{j}+a^{2}\partial_{j}\delta A_{-}\wedge\delta B_{j}\nonumber\\
 & \phantom{=}-\nabla^{2}\delta A_{-}\wedge\delta\lambda^{1}+a^{2}\nabla^{2}\delta A_{-}\wedge\delta\lambda^{2}+a^{2}\partial_{j}\delta B_{-}\wedge\delta A_{j}\nonumber\\
 & \phantom{=}+a^{2}\nabla^{2}\delta B_{-}\wedge\delta\lambda^{1}-a^{2}\delta B_{-}\wedge\delta\lambda^{2}+\partial_{-}\delta A_{j}\wedge\delta A_{j}-2a^{2}\partial_{-}\delta A_{j}\wedge\delta B_{j}\nonumber\\
 & \phantom{=}+\partial_{i}\partial_{-}\delta A_{i}\wedge\delta\lambda^{1}-a^{2}\partial_{i}\partial_{-}\delta A_{i}\wedge\delta\lambda^{2}-a^{2}\partial_{i}\partial_{-}\delta B_{i}\wedge\delta\lambda^{1}\nonumber\\
 & \phantom{=}+\partial_{-}\delta p^{-}\wedge\delta\lambda^{1}+\partial_{-}\delta\pi^{-}\wedge\delta\lambda^{2},
\label{eq:4.1}
\end{align}
with
\begin{equation}
\textnormal{Ker}~\omega_{1}=\textnormal{span}\left\{ \frac{\delta}{\delta A_{+}},\frac{\delta}{\delta B_{+}},X\right\} .
\label{eq:4.2}
\end{equation}

The canonical field equations for the extended evolution vector field
\begin{equation}
\Delta\equiv\partial_{\tau}A_{\mu}\frac{\delta}{\delta A_{\mu}}+\partial_{\tau}B_{\mu}\frac{\delta}{\delta B_{\mu}}+\partial_{\tau}p^{-}\frac{\delta}{\delta p^{-}}+\partial_{\tau}\pi^{-}\frac{\delta}{\delta\pi^{-}}+\partial_{\tau}\lambda^{a}\frac{\delta}{\delta\lambda^{a}}
\label{eq:4.3}
\end{equation}
can be obtained from (\ref{eq:3.1}), with $\omega_{0}$ replaced by $\omega_{1}$, considering the canonical Hamiltonian written in terms of the constraints as
\begin{align}
H_{c} & =-\frac{1}{2a^{4}}\left(\pi^{-}\right)^{2}-\frac{1}{a^{2}}p^{-}\pi^{-}-\phi_{1}A_{+}-\phi_{2}B_{+}\nonumber\\
 & \phantom{=}+\frac{1}{4}F_{ij}F^{ij}-\frac{a^{2}}{2}G_{ij}F^{ij}+\frac{a^{2}}{2}B_{i}B^{i},
\label{eq:4.4}
\end{align}
with the constraints $\phi_{a}$ given by Eq.~(\ref{eq:3.6}).

We start by computing
\begin{align}
\delta H_{c} & =\nabla^{2}\left(A_{+}-a^{2}B_{+}\right)\delta A_{-}+a^{2}\left(B_{+}-\nabla^{2}A_{+}\right)\delta B_{-}\nonumber\\
 & \phantom{=}+\left(\partial_{-}A_{+}-\frac{1}{a^{2}}\pi^{-}\right)\delta p^{-}+\left(\partial_{-}B_{+}-\frac{1}{a^{4}}\left(\pi^{-}+a^{2}p^{-}\right)\right)\delta\pi^{-}\nonumber\\
 & \phantom{=}+\left[a^{2}\partial_{i}G^{ij}-\partial_{i}F^{ij}+\partial_{j}\partial_{-}\left(a^{2}B_{+}-A_{+}\right)\right]\delta A_{j}\nonumber\\
 & \phantom{=}+\left[a^{2}\partial_{i}F^{ij}+a^{2}\left(B^{j}+\partial_{j}\partial_{-}A_{+}\right)\right]\delta B_{j}-\phi_{1}\delta A_{+}-\phi_{2}\delta B_{+}.
\label{eq:4.6}
\end{align}
For $i_{\Delta}\omega_{1}$, using $i_{\Delta}\delta\xi^{I}=\partial_{\tau}\xi^{I}$, we obtain
\begin{align}
i_{\Delta}\omega_{1} & =\partial_{\tau}\left[p^{-}-\partial_{j}A_{j}+a^{2}\partial_{j}B_{j}+\nabla^{2}\left(\lambda^{1}-a^{2}\lambda^{2}\right)\right]\delta A_{-}\nonumber\\
 & \phantom{=}+\partial_{\tau}\left[\pi^{-}+a^{2}\partial_{j}A_{j}-a^{2}\left(\nabla^{2}\lambda^{1}-\lambda^{2}\right)\right]\delta B_{-}\nonumber\\
 & \phantom{=}+\partial_{\tau}\left[-A_{-}+\partial_{-}\lambda^{1}\right]\delta p^{-}+\partial_{\tau}\left[-B_{-}+\partial_{-}\lambda^{2}\right]\delta\pi^{-}\nonumber\\
 & \phantom{=}+\partial_{\tau}\left[F_{-j}-a^{2}G_{-j}+\partial_{-}A_{j}-a^{2}\partial_{-}B_{j}-\partial_{j}\partial_{-}\left(\lambda^{1}-a^{2}\lambda^{2}\right)\right]\delta A_{j}\nonumber\\
 & \phantom{=}+\partial_{\tau}\left[a^{2}F_{j-}-a^{2}\partial_{-}A_{j}+a^{2}\partial_{j}\partial_{-}\lambda^{1}\right]\delta B_{j}\nonumber\\
 & \phantom{=}+\partial_{\tau}\left[\partial_{-}p^{-}-\nabla^{2}\left(A_{-}-a^{2}B_{-}\right)+\partial_{i}\partial_{-}\left(A_{i}-a^{2}B_{i}\right)\right]\delta\lambda^{1}\nonumber\\
 & \phantom{=}+\partial_{\tau}\left[\partial_{-}\pi^{-}+a^{2}\nabla^{2}A_{-}-a^{2}B_{-}-a^{2}\partial_{i}\partial_{-}A_{i}\right]\delta\lambda^{2}.
\label{eq:4.7}
\end{align}
Next, we turn to the
constraint equations. The $\delta A_{+}$ and $\delta B_{+}$ components of $i_{\Delta}\omega_{1}=-\delta H_{c}$ yield $\phi_{1}=0$ and $\phi_{2}=0$, as expected. The $\delta\lambda^{1}$ and $\delta\lambda^{2}$ components lead to
\begin{subequations}\label{eq:4.8}
\begin{align}
\partial_{\tau}\left[\partial_{-}p^{-}+\partial_{i}F_{-i}-a^{2}\partial_{i}G_{-i}\right] & =\partial_{\tau}\phi_{1}=0,\label{eq:4.8a}\\
\partial_{\tau}\left[\partial_{-}\pi^{-}-a^{2}\partial_{i}F_{-i}-a^{2}B_{-}\right] & =\partial_{\tau}\phi_{2}=0,\label{eq:4.8b}
\end{align}
\end{subequations}
which are consistency conditions for $\phi_{1}$ and $\phi_{2}$, while, from the components in the momentum directions, we have
\begin{subequations}\label{eq:4.9}
\begin{align}
\delta p^{-} & \implies\pi^{-}=a^{2}F^{+-}+a^{2}\partial_{\tau}\partial_{-}\lambda^{1},\label{eq:deltappi1}\\
\delta\pi^{-} & \implies p^{-}=a^{2}G^{+-}-\frac{1}{a^{2}}\pi^{-}+a^{2}\partial_{\tau}\partial_{-}\lambda^{2}.\label{eq:deltappi2}
\end{align}
\end{subequations}
Note that Eq.~(\ref{eq:deltappi1}) corresponds to (\ref{eq:1.13b}) with $A_{+}$ replaced by $A_{+}+\partial_{\tau}\lambda^{1}$, while the second equation above, \eqref{eq:deltappi2}, can be rewritten as
\begin{equation}
p^{-}=a^{2}G^{+-}-F^{+-}+\partial_{\tau}\partial_{-}\left(a^{2}\lambda^{2}-\lambda^{1}\right),
\label{eq:4.10}
\end{equation}
which is (\ref{eq:1.13a}) with the same replacement for $A_{+}$ and with $B_{+}$ replaced by $B_{+}+\partial_{\tau}\lambda^{2}$.

The $\delta A_{-}$ component of $i_{\Delta}\omega_{1}+\delta H_{c}=0$ yields
\begin{equation}
\partial_{\tau}p^{-}-\partial_{j}F^{j-}+a^{2}\partial_{j}G^{j-}+\nabla^{2}\partial_{\tau}\left[\lambda^{1}-a^{2}\lambda^{2}\right]=0.
\label{eq:A}
\end{equation}
Combined with (\ref{eq:deltappi2}), this gives
\begin{equation}
a^{2}\partial_{\mu}G^{\mu-}-\partial_{\mu}F^{\mu-}+\left[\partial_{\tau}\partial_{-}-\nabla^{2}\right]\left(a^{2}\partial_{\tau}\lambda^{2}-\partial_{\tau}\lambda^{1}\right)=0,
\label{eq:4.12}
\end{equation}
which is equivalent to the $\nu=-$ component of the field equations (\ref{eq:02a}) up to terms in the multipliers.

For the $\delta B_{-}$ component, we have
\begin{equation}
\partial_{\tau}\pi^{-}+a^{2}\partial_{j}F^{j-}+a^{2}B^{-}-a^{2}\partial_{\tau}\left(\nabla^{2}\lambda^{1}-\lambda^{2}\right)=0\,,
\label{eq:4.13}
\end{equation}
which,
using (\ref{eq:deltappi1}),
leads to
\begin{equation}
a^{2}\partial_{\mu}F^{\mu-}+a^{2}B^{-}+a^{2}\partial_{\tau}\left(\partial_{\tau}\partial_{-}-\nabla^{2}\right)\lambda^{1}+a^{2}\partial_{\tau}\lambda^{2}=0.
\label{eq:4.14}
\end{equation}
This is equivalent to (\ref{eq:02b}) for $\nu=-$, up to terms in the multipliers.

The $\delta A_{i}$ equation yields
\begin{equation}
\partial_{\mu}F^{\mu j}-a^{2}\partial_{\mu}G^{\mu j}+\partial_{j}\partial_{\tau}\partial_{-}\left(\lambda^{1}-a^{2}\lambda^{2}\right)=0,
\label{eq:4.15}
\end{equation}
which is equivalent to the $j$ component of (\ref{eq:02a}) up to terms in the multipliers, and the $\delta B_{i}$ component becomes
\begin{equation}
a^{2}\partial_{\mu}F^{\mu j}+a^{2}B^{j}+a^{2}\partial_{j}\partial_{-}\partial_{\tau}\lambda^{1}=0,
\label{eq:4.16}
\end{equation}
which is the $j$ component of (\ref{eq:02b}), also up to terms in the multipliers.

We now collect these results in covariant form. First, note that $\phi_{1}=0$ together with (\ref{eq:deltappi2}) gives
\begin{equation}
\partial_{\mu}F^{\mu+}-a^{2}\partial_{\mu}G^{\mu+}=\partial^{+}\left(\partial^{+}\partial_{\tau}\right)\left(\lambda^{1}-a^{2}\lambda^{2}\right).
\label{eq:4.17}
\end{equation}
We also find
\begin{subequations}\label{eq:4.18}
\begin{gather}
\partial_{\mu}F^{\mu-}-a^{2}\partial_{\mu}G^{\mu-}  =\partial^{-}\left(\nabla^{2}-\partial_{\tau}\partial^{+}\right)\left(\lambda^{1}-a^{2}\lambda^{2}\right),\label{eq:4.18a}\\
\partial_{\mu}F^{\mu j}-a^{2}\partial_{\mu}G^{\mu j}  =\partial^{j}\left(\partial_{\tau}\partial^{+}\right)\left(\lambda^{1}-a^{2}\lambda^{2}\right),\label{eq:4.18b}
\end{gather}
\end{subequations}
therefore,
\begin{equation}
\partial_{\mu}F^{\mu\nu}-a^{2}\partial_{\mu}G^{\mu\nu}=f^{\nu},
\label{eq:4.19}
\end{equation}
where
\begin{align}
f^{\nu} & \equiv\left(\delta_{+}^{\nu}\partial^{+}+\delta_{j}^{\nu}\partial^{j}\right)\left(\partial_{\tau}\partial^{+}\right)\left(\lambda^{1}-a^{2}\lambda^{2}\right)\nonumber\\
 & \phantom{\equiv}+\delta_{-}^{\nu}\partial^{-}\left(\nabla^{2}-\partial_{\tau}\partial^{+}\right)\left(\lambda^{1}-a^{2}\lambda^{2}\right).
\label{eq:4.20}
\end{align}

On the other hand, $\phi_{2}=0$ together with Eq. (\ref{eq:deltappi1}) gives
\begin{equation}
\partial_{\mu}F^{\mu+}+B^{+}=\partial^{+}\left(\partial_{\tau}\partial^{+}\lambda^{1}\right).
\label{eq:4.21}
\end{equation}
The remaining equations are given by
\begin{subequations}\label{eq:4.22}
\begin{gather}
\partial_{\mu}F^{\mu-}+B^{-}  =\partial^{-}\left[\left(\nabla^{2}-\partial_{\tau}\partial^{+}\right)\lambda^{1}-\lambda^{2}\right],\label{eq:4.22a}\\
\partial_{\mu}F^{\mu j}+B^{j}  =\partial^{j}\left(\partial_{\tau}\partial^{+}\lambda^{1}\right),\label{eq:4.22b}
\end{gather}
\end{subequations}
that is,
\begin{equation}
\partial_{\mu}F^{\mu\nu}+B^{\nu}=g^{\nu},
\label{eq:4.23}
\end{equation}
where
\begin{equation}
g^{\nu}  \equiv\left(\delta_{+}^{\nu}\partial^{+}+\delta_{j}^{\nu}\partial^{j}\right)\left(\partial_{\tau}\partial^{+}\lambda^{1}\right)
 +\delta_{-}^{\nu}\partial^{-}\left[\left(\nabla^{2}-\partial_{\tau}\partial^{+}\right)\lambda^{1}-\lambda^{2}\right].
\label{eq:4.24}
\end{equation}
Thus, the multipliers enter the field equations only through the combinations
\begin{equation}
\bar{A}_{+}\equiv A_{+}+\partial_{\tau}\lambda^{1},\qquad\bar{B}_{+}\equiv B_{+}+\partial_{\tau}\lambda^{2}.
\label{eq:4.25}
\end{equation}
If $\bar{A}_{\mu}\equiv\left(\bar{A}_{+},A_{-},A_{i}\right)$ and $\bar{B}_{\mu}\equiv\left(\bar{B}_{+},B_{-},B_{i}\right)$, and $\bar{F}_{\mu\nu}$ and $\bar{G}_{\mu\nu}$ are the corresponding field strengths, Eqs.~(\ref{eq:4.19}) and (\ref{eq:4.23}) become
\begin{subequations}\label{eq:4.26}
\begin{gather}
\partial_{\mu}\bar{F}^{\mu\nu}-a^{2}\partial_{\mu}\bar{G}^{\mu\nu}=0,\label{eq:4.26a}\\
\partial_{\mu}\bar{F}^{\mu\nu}+\bar{B}^{\nu}=0,\label{eq:4.26b}
\end{gather}
\end{subequations}
which are the Lagrangian field equations (\ref{eq:1.2}). Compatibility between the canonical and Lagrangian field equations is therefore achieved by identifying $\bar{A}_{+}$ and $\bar{B}_{+}$ with the Lagrangian fields $A_{+}$ and $B_{+}$; one may, for instance, take $\lambda^{a}$ independent of $\tau$.

\section{Gauge fixing}\label{sec:gauge}

The null vector (\ref{eq:3.26}) shows that $\omega_{1}$ is still degenerate, which calls for a gauge condition \cite{barcelos-neto_faddeev-jackiw_1992}. Since the null vector depends on a single arbitrary function, one condition is needed. The field $B_{\mu}$ is invariant under gauge transformations, and $\partial^{\mu}B_{\mu}=0$ follows from the field equations, so no gauge condition is imposed on it. We choose the null-plane gauge
\begin{equation}
\chi\equiv A_{-}=0.
\label{eq:5.1}
\end{equation}
It is attained with $\Lambda=-\left(1/\partial_{-}\right)A_{-}$. The residual freedom, given by functions independent of $x^{-}$, is fixed by the boundary conditions. In the original higher-derivative formulation, the null-plane gauge consists of three conditions, $A_{-}=0$, $\partial_{+}A_{-}=0$ and a third one, required to preserve the second \cite{bertin_nullplane_gauge_2010}. Here, a single condition is enough.

Once the constraints are imposed, the terms $-\phi_{1}A_{+}-\phi_{2}B_{+}$ drop from the Hamiltonian, and $A_{+}$, $B_{+}$ are removed from the extended phase space \cite{barcelos-neto_faddeev-jackiw_1992}; their role is taken over by $\partial_{\tau}\lambda^{1}$ and $\partial_{\tau}\lambda^{2}$. Preservation of (\ref{eq:5.1}) in $\tau$ then requires $\pi^{-}=a^{2}\partial_{-}\partial_{\tau}\lambda^{1}$, which determines $\partial_{\tau}\lambda^{1}$.

The gauge condition is implemented through the twice-extended fundamental 1-form
\begin{equation}
\theta_{2}\equiv\theta_{1}+\chi\delta\gamma=\theta_{0}+\phi_{a}\delta\lambda^{a}+A_{-}\delta\gamma\,,
\label{eq:5.2}
\end{equation}
defined on the twice-extended phase space $M_{2}$, with coordinates
\begin{equation}
\xi^{I}\equiv\left(A_{-},B_{-},p^{-},\pi^{-},A_{i},B_{i},\lambda^{a},\gamma\right),
\label{eq:5.3}
\end{equation}
and the corresponding symplectic 2-form is given by
\begin{equation}
\omega_{2}=\omega_{1}+\delta A_{-}\wedge\delta\gamma.
\label{eq:5.4}
\end{equation}
The symplectic matrix can be cast as
\begin{equation}
\Omega_{2}\left(x,y\right)\equiv\left(\begin{array}{cc}
\bar{\Omega}_{1} & e\\
-e^{T} & 0
\end{array}\right)_{x}\delta^{3}\left(x-y\right),
\label{eq:5.5}
\end{equation}
where $e$ is the column
\begin{equation}
e\equiv\left(\begin{array}{cccccccccc}
1 & 0 & 0 & 0 & 0 & 0 & 0 & 0 & 0 & 0\end{array}\right)^{T},
\label{eq:5.5b}
\end{equation}
whose only nonvanishing entry is in the $A_{-}$ position.

To compute its determinant, we apply Schur's formula with respect to $\Omega_{4\times4}$, as before, and then with respect to $B_{4\times4}$. The remaining Schur complement, in the sector $\left(\lambda^{1},\lambda^{2},\gamma\right)$, is
\begin{equation}
S_{3\times3}=\left(\begin{array}{ccc}
0 & 0 & -\partial_{-}\\
0 & 2a^{2}\partial_{-} & 0\\
-\partial_{-} & 0 & 0
\end{array}\right),
\label{eq:5.6}
\end{equation}
and therefore
\begin{equation}
\det\Omega_{2}=\det B_{4\times4}\det S_{3\times3}\propto\left(\det\partial_{-}\right)^{7}.
\label{eq:5.9}
\end{equation}
The constant factor, proportional to $a^{10}$, is absorbed into the path-integral normalization. The determinant is field independent and well defined under Dirichlet conditions in the transverse directions $x^{i}$ and antiperiodic conditions in $x^{-}$.

The eight fields $\left(A_{-},B_{-},p^{-},\pi^{-},A_{i},B_{i}\right)$, subject to $\phi_{1}=\phi_{2}=\chi=0$, leave five independent functions on $\Sigma$. Since the null-plane dynamics is of first order in $\partial_{+}$, they correspond to the five degrees of freedom of the model: two of the massless field and three of the massive one.

Since $\Omega_{2}$ is invertible, its inverse defines the fundamental brackets
\begin{equation}
\left\{ \xi^{I}\left(x\right),\xi^{J}\left(y\right)\right\}\equiv\left(\Omega_{2}^{-1}\right)^{IJ}\left(x,y\right).
\label{eq:br0}
\end{equation}
At equal $\tau$, the nonvanishing brackets among the original variables are
{\allowdisplaybreaks
\begin{subequations}\label{eq:br}
\begin{gather}
\left\{ B_{-}\left(x\right),B_{-}\left(y\right)\right\}  =-\frac{1}{2a^{2}}\,\partial_{-}^{x}\delta^{3}\left(x-y\right),\\
\left\{ B_{-}\left(x\right),B_{i}\left(y\right)\right\}  =-\frac{1}{2a^{2}}\,\partial_{i}^{x}\delta^{3}\left(x-y\right),\\
\left\{ B_{i}\left(x\right),B_{j}\left(y\right)\right\}  =\frac{1}{2a^{4}}\left(\delta_{ij}-a^{2}\partial_{i}^{x}\partial_{j}^{x}\right)\frac{1}{\partial_{-}^{x}}\delta^{3}\left(x-y\right),\\
\left\{ A_{i}\left(x\right),B_{j}\left(y\right)\right\}  =\frac{1}{2a^{2}}\,\delta_{ij}\frac{1}{\partial_{-}^{x}}\delta^{3}\left(x-y\right),\\
\left\{ B_{-}\left(x\right),\pi^{-}\left(y\right)\right\}  =\frac{1}{2}\,\delta^{3}\left(x-y\right),\\
\left\{ p^{-}\left(x\right),A_{i}\left(y\right)\right\}  =\frac{1}{2}\,\partial_{i}^{x}\frac{1}{\partial_{-}^{x}}\delta^{3}\left(x-y\right),\\
\left\{ p^{-}\left(x\right),p^{-}\left(y\right)\right\}  =\frac{1}{2}\nabla_{x}^{2}\frac{1}{\partial_{-}^{x}}\delta^{3}\left(x-y\right),\\
\left\{ p^{-}\left(x\right),\pi^{-}\left(y\right)\right\}  =-\frac{a^{2}}{2}\nabla_{x}^{2}\frac{1}{\partial_{-}^{x}}\delta^{3}\left(x-y\right),\\
\left\{ \pi^{-}\left(x\right),\pi^{-}\left(y\right)\right\}  =\frac{a^{2}}{2}\frac{1}{\partial_{-}^{x}}\delta^{3}\left(x-y\right).
\end{gather}
\end{subequations}}%
With the boundary conditions adopted here,
\begin{equation}
\frac{1}{\partial_{-}^{x}}\delta^{3}\left(x-y\right)=\frac{1}{2}\epsilon\left(x^{-}-y^{-}\right)\delta^{2}\left(x-y\right),
\label{eq:br-eps}
\end{equation}
where $\epsilon$ is the sign function. The brackets of $\phi_{1}$, $\phi_{2}$ and $\chi$ with every variable in (\ref{eq:br}) vanish, so these conditions hold strongly. The same brackets follow from Dirac's method, if we take the constraints of Ref.~\cite{bertin_reduced-order_2024} and add the condition $A_{-}=0$.

The two sectors of the model can be made explicit by considering the combination
\begin{equation}
\mathcal{A}_{i}\equiv A_{i}-a^{2}\left(B_{i}-\partial_{i}\frac{1}{\partial_{-}}B_{-}\right),
\label{eq:br-A}
\end{equation}
which satisfies
\begin{subequations}\begin{gather}
\left\{ \mathcal{A}_{i}\left(x\right),\mathcal{A}_{j}\left(y\right)\right\}=-\frac{1}{2}\delta_{ij}\frac{1}{\partial_{-}^{x}}\delta^{3}\left(x-y\right), \\
\left\{ \mathcal{A}_{i}\left(x\right),B_{-}\left(y\right)\right\}=\left\{ \mathcal{A}_{i}\left(x\right),B_{j}\left(y\right)\right\}=0.
\label{eq:br-dec}
\end{gather}\end{subequations}
The fields $\mathcal{A}_{i}$ obey the brackets of the transverse Maxwell field in the null-plane gauge, while $\left(B_{-},B_{i}\right)$ describe the massive sector. The combinations $B_{i}-\partial_{i}\left(1/\partial_{-}\right)B_{-}$ of the massive field have brackets of the opposite sign, as expected from the negative-norm character of the massive mode in Podolsky's theory.

In instant form, the symplectic matrix separates into blocks for the canonical pairs of $A_{\mu}$ and $B_{\mu}$ \cite{nogueira_reduction_2019}, but $A_{\mu}$ still contains both modes. Here $\mathcal{A}_{i}$ satisfies $\square\mathcal{A}_{i}=0$, so the separation holds for the brackets and for the field equations. With these brackets, the evolution generated by $H_{c}$ consists of two modes that satisfy $\square\,\varphi=0$ and three that satisfy $\left(1+a^{2}\square\right)\varphi=0$, where $\square=2\partial_{+}\partial_{-}-\nabla^{2}$.

Gauge conditions involving $A_{+}$ or $\tau$-derivatives, such as covariant or generalized Coulomb conditions of the kind used in Podolsky's theory \cite{bertin_canonical_2011}, require a different treatment and are not considered here.

\section{Symplectic path-integral quantization}\label{sec:pathintegral}

We now formulate the path integral without explicitly constructing Darboux
coordinates. Following Toms \cite{toms_faddeev-jackiw_2015}, we use the
gauge-fixed variables as local coordinates. If $\zeta^{I}$ denotes a set of
Darboux coordinates and
$\xi^{I}$ denotes the variables used in Eq. (\ref{eq:5.3}), the Jacobian
of the transformation between these coordinate systems is fixed by the
symplectic matrix itself. Thus, up to an overall normalization,
\begin{equation}
\mathcal{D}\zeta=\left|\det\Omega_{2}\right|^{1/2}\mathcal{D}\xi .
\label{eq:6.1}
\end{equation}
This is the symplectic form of the functional measure: the determinant
that appears in the measure is not an additional Faddeev--Popov ansatz,
but the volume element induced by the regular 2-form. It holds for the symplectic algorithm in the form of Ref.~\cite{barcelos-neto_faddeev-jackiw_1992}, which is the one used here.

The same strategy was used in the functional treatment of the two-dimensional
BF model, in particular in Sec. 5.2 of Ref. \cite{bertin_symplectic_bf_2025};
see also the path-integral construction of Ref. \cite{caro_path_2023}.
There, the constraints and gauge conditions enter directly into the
fundamental 1-form. The determinant of the extended symplectic matrix then
contains the Faddeev--Popov factor.

Before eliminating the auxiliary variables, the generating functional
is written as
\begin{equation}
Z=N\int \mathcal{D}\xi\,\left|\det\Omega_{2}\right|^{1/2}
\exp\left\{i\int d\tau\left[i_{\Delta_{2}}\theta_{2}-H_{c}\right]\right\},
\label{eq:6.2}
\end{equation}
where $\Delta_{2}\equiv\Delta+\partial_{\tau}\gamma\,\delta/\delta\gamma$
is the extension to $M_{2}$ of the evolution vector field (\ref{eq:4.3}). The symbol
$i_{\Delta_{2}}$ denotes the same interior product used in Sec.~\ref{sec:constraints}; in particular,
$i_{\Delta_{2}}\delta\xi^{I}=\partial_{\tau}\xi^{I}$. Integrating by parts in
the terms containing $\lambda^{a}$ and $\gamma$, and absorbing the
field-independent determinants of $\partial_{\tau}$ into $N$, one obtains the
more familiar constrained form
\begin{equation}
Z=N\int \mathcal{D}\mu_{0}\,\left|\det\Omega_{2}\right|^{1/2}
\delta\left[\phi_{1}\right]\delta\left[\phi_{2}\right]
\delta\left[\chi\right] \exp\left\{i\int d\tau\left[i_{\Delta_{2}}\theta_{0}-H_{c}\right]\right\},
\label{eq:6.3}
\end{equation}
where $i_{\Delta_{2}}\theta_{0}$ is understood as the contraction restricted
to the original phase-space directions. The corresponding functional measure is
\begin{equation}
\mathcal{D}\mu_{0} \equiv  \mathcal{D}A_{-}\mathcal{D}A_{i}\,\mathcal{D}B_{-}\mathcal{D}B_{i}\,\mathcal{D}p^{-}\,\mathcal{D}\pi^{-}.
\label{eq:6.4}
\end{equation}
Here $H_{c}$ is evaluated on $\phi_{a}=0$, so it does not depend on $A_{+}$ and $B_{+}$. Representing $\delta\left[\phi_{a}\right]$ by Fourier integrals restores them as integration variables.

Since $\delta[\chi]=\delta[A_{-}]$ sets $A_{-}=0$ for every $\tau$, we have
$\partial_{\tau}A_{-}=0$, and the term $p^{-}\delta A_{-}$ of $\theta_{0}$ does not
contribute to $i_{\Delta_{2}}\theta_{0}$. Using Eq.~(\ref{eq:1.15}), the remaining contraction is
\begin{equation}
i_{\Delta_{2}}\theta_{0}=\pi^{-}\partial_{\tau}B_{-}+X_{i}\,\partial_{\tau}A_{i}-a^{2}F_{-i}\,\partial_{\tau}B_{i},
\qquad X_{i}\equiv F_{-i}-a^{2}G_{-i}.
\label{eq:7.1}
\end{equation}
Let $\tilde{H}$ denote the canonical Hamiltonian $H_{c}$ of Eq.~(\ref{eq:4.4}) with the terms $-\phi_{1}A_{+}-\phi_{2}B_{+}$ removed, i.e.,
\begin{equation}
\tilde{H}=-\frac{1}{2a^{4}}\left(\pi^{-}\right)^{2}-\frac{1}{a^{2}}p^{-}\pi^{-}+\frac{1}{4}F_{ij}F^{ij}-\frac{a^{2}}{2}G_{ij}F^{ij}+\frac{a^{2}}{2}B_{i}B^{i},
\label{eq:7.2}
\end{equation}
where, in null-plane coordinates, $F_{ij}F^{ij}=F_{ij}F_{ij}$, $G_{ij}F^{ij}=G_{ij}F_{ij}$ and $B_{i}B^{i}=-B_{i}B_{i}$.
Next we represent each delta functional of Eq.~(\ref{eq:6.3}) by a Fourier integral,
\begin{equation}
\delta[\phi_{1}]=\int\mathcal{D}A_{+}\,e^{\,i\int d^{4}x\,A_{+}\phi_{1}},\qquad
\delta[\phi_{2}]=\int\mathcal{D}B_{+}\,e^{\,i\int d^{4}x\,B_{+}\phi_{2}},
\label{eq:7.3}
\end{equation}
where constant factors are absorbed into $N$. The variables $A_{+}$ and $B_{+}$ thus reappear as Lagrange multipliers. Inserting (\ref{eq:7.1})--(\ref{eq:7.3}) in (\ref{eq:6.3}), we have
\begin{equation}
Z=N\int\mathcal{D}\mu_{0}\,\mathcal{D}A_{+}\mathcal{D}B_{+}\;\delta[A_{-}]\,
\exp\left\{i\int d^{4}x\,\mathcal{L}_{H}\right\},
\label{eq:7.4}
\end{equation}
with
\begin{equation}
\mathcal{L}_{H}\equiv\pi^{-}\partial_{\tau}B_{-}+X_{i}\,\partial_{\tau}A_{i}-a^{2}F_{-i}\,\partial_{\tau}B_{i}+A_{+}\phi_{1}+B_{+}\phi_{2}-\tilde{H}.
\label{eq:7.5}
\end{equation}
The momenta $p^{-}$ and $\pi^{-}$ appear in $\mathcal{L}_{H}$ only through the terms displayed in (\ref{eq:7.2}) and through $\phi_{1}$ and $\phi_{2}$, which are linear in them. In the gauge $A_{-}=0$, we have $F_{-i}=\partial_{-}A_{i}$.

\paragraph{Integration over $p^{-}$:} Now, we integrate by parts in $x^{-}$, discarding boundary terms. Collecting the terms in $p^{-}$ from $A_{+}\phi_{1}$ and from $-\tilde{H}$, we obtain
\begin{equation}
p^{-}\left(\frac{1}{a^{2}}\pi^{-}-\partial_{-}A_{+}\right).
\label{eq:7.6}
\end{equation}
The exponent is linear in $p^{-}$, so the integral gives a delta functional,
\begin{equation}
\int\mathcal{D}p^{-}\,\exp\left\{i\int d^{4}x\,p^{-}\left(\frac{1}{a^{2}}\pi^{-}-\partial_{-}A_{+}\right)\right\}
\;\propto\;\delta\!\left[\pi^{-}-a^{2}\partial_{-}A_{+}\right],
\label{eq:7.7}
\end{equation}
where the proportionality constant is a field-independent determinant, $\det a^{2}$, absorbed into $N$. Equation (\ref{eq:7.7}) reproduces, within the path integral, the relation $\pi^{-}=a^{2}F^{+-}$ of Eq.~(\ref{eq:1.13b}) for $A_{-}=0$.

\paragraph{Integration over $\pi^{-}$:} After the previous step, the terms in $\mathcal{L}_{H}$ still containing $\pi^{-}$ read
\begin{equation}
\pi^{-}\partial_{\tau}B_{-}+B_{+}\partial_{-}\pi^{-}+\frac{1}{2a^{4}}\left(\pi^{-}\right)^{2}
=\pi^{-}\left(\partial_{\tau}B_{-}-\partial_{-}B_{+}\right)+\frac{1}{2a^{4}}\left(\pi^{-}\right)^{2},
\label{eq:7.8}
\end{equation}
where we integrated $B_{+}\partial_{-}\pi^{-}$ by parts. The integration over $\pi^{-}$ can be done using the delta functional of Eq.~(\ref{eq:7.7}), which sets $\pi^{-}=a^{2}\partial_{-}A_{+}$.  In this way, (\ref{eq:7.8}) becomes
\begin{equation}
a^{2}\partial_{-}A_{+}\left(\partial_{\tau}B_{-}-\partial_{-}B_{+}\right)+\frac{1}{2}\left(\partial_{-}A_{+}\right)^{2}
=-a^{2}G_{+-}F_{+-}+\frac{1}{2}F_{+-}^{2},
\label{eq:7.9}
\end{equation}
where we used $G_{+-}=\partial_{\tau}B_{-}-\partial_{-}B_{+}$ and $F_{+-}=-\partial_{-}A_{+}$ for $A_{-}=0$.
The same result follows by treating $p^{-}$ and $\pi^{-}$ together as a Gaussian integral.
The quadratic form in $\left(p^{-},\pi^{-}\right)$ has matrix
$\left(\begin{smallmatrix}0 & 1/a^{2}\\ 1/a^{2} & 1/a^{4}\end{smallmatrix}\right)$ (up to a factor $1/2$), whose determinant is $-1/a^{4}$. The form is indefinite, so the integral is of Fresnel type, and the determinant is a constant absorbed into $N$.

\paragraph{Terms with $A_{+}$ and $B_{+}$:} The fields $A_{+}$ and $B_{+}$ multiply the remaining parts of the constraints. For $A_{+}$, the part of $\phi_{1}$ without $p^{-}$ is $\partial_{i}X_{i}$, with $X_{i}$ as in (\ref{eq:7.1}). Integrating by parts in $x^{i}$ and combining with the term $X_{i}\,\partial_{\tau}A_{i}$ of (\ref{eq:7.1}), we have
\begin{equation}
X_{i}\,\partial_{\tau}A_{i}+A_{+}\partial_{i}X_{i}=X_{i}\left(\partial_{\tau}A_{i}-\partial_{i}A_{+}\right)=\left(F_{-i}-a^{2}G_{-i}\right)F_{+i}.
\label{eq:7.10}
\end{equation}
For $B_{+}$, the part of $\phi_{2}$ without $\pi^{-}$ is $-a^{2}\partial_{i}F_{-i}-a^{2}B_{-}$. Together with $-a^{2}F_{-i}\,\partial_{\tau}B_{i}$ this gives
\begin{align}
-a^{2}F_{-i}\,\partial_{\tau}B_{i}-a^{2}B_{+}\partial_{i}F_{-i}-a^{2}B_{+}B_{-}
&=-a^{2}F_{-i}\left(\partial_{\tau}B_{i}-\partial_{i}B_{+}\right)-a^{2}B_{+}B_{-}\nonumber\\
&=-a^{2}F_{-i}G_{+i}-a^{2}B_{+}B_{-}.
\label{eq:7.11}
\end{align}
Finally, the part of $-\tilde{H}$ without $p^{-}$ and $\pi^{-}$ is
\begin{equation}
-\frac{1}{4}F_{ij}F_{ij}+\frac{a^{2}}{2}G_{ij}F_{ij}+\frac{a^{2}}{2}B_{i}B_{i}.
\label{eq:7.12}
\end{equation}

After the integrations over $p^{-}$ and $\pi^{-}$, the integrand in the exponent of (\ref{eq:7.4}) is the sum of (\ref{eq:7.9})--(\ref{eq:7.12}),
\begin{align}
\mathcal{L}_{H}^{\mathrm{red}}&=\frac{1}{2}F_{+-}^{2}-a^{2}G_{+-}F_{+-}+F_{+i}\left(F_{-i}-a^{2}G_{-i}\right)-a^{2}G_{+i}F_{-i}-a^{2}B_{+}B_{-}\nonumber\\
&\quad-\frac{1}{4}F_{ij}F_{ij}+\frac{a^{2}}{2}G_{ij}F_{ij}+\frac{a^{2}}{2}B_{i}B_{i}.
\label{eq:7.13}
\end{align}
On the other hand, in null-plane coordinates, with $F^{+-}=-F_{+-}$, $F^{\pm i}=-F_{\mp i}$ and $B_{\mu}B^{\mu}=2B_{+}B_{-}-B_{i}B_{i}$, the Lagrangian density (\ref{eq:1.1}) is
\begin{align}
L&=\frac{1}{2}F_{+-}^{2}+F_{+i}F_{-i}-\frac{1}{4}F_{ij}F_{ij}-a^{2}B_{+}B_{-}+\frac{a^{2}}{2}B_{i}B_{i}\nonumber\\
&\quad-a^{2}\left(G_{+-}F_{+-}+G_{+i}F_{-i}+G_{-i}F_{+i}\right)+\frac{a^{2}}{2}G_{ij}F_{ij}.
\label{eq:7.14}
\end{align}
The two expressions coincide term by term. Therefore
\begin{align}
Z&=N\int\mathcal{D}A_{+}\mathcal{D}A_{i}\,\mathcal{D}B_{+}\mathcal{D}B_{-}\mathcal{D}B_{i}\;\delta[A_{-}]\;\exp\left\{i\int d^{4}x\,L\right\}\nonumber\\
&=N\int\mathcal{D}A_{\mu}\mathcal{D}B_{\mu}\;\delta[A_{-}]\;e^{\,iS[A,B]},
\label{eq:7.15}
\end{align}
with $S=\int d^{4}x\,L$ the action of the Reduced Podolsky Model.
Equation (\ref{eq:7.15}) is the Lagrangian path integral of the model in the null-plane gauge $A_{-}=0$. The Faddeev--Popov determinant of this gauge is $\det\partial_{-}$, which does not depend on the fields, since $\delta A_{-}=\partial_{-}\Lambda$ in Eq.~(\ref{eq:3.26}). It is therefore contained in the normalization $N$, in agreement with the field-independent determinant found in Eq.~(\ref{eq:5.9}). More precisely, the sector $\left(\lambda^{1},\gamma\right)$ of Eq.~(\ref{eq:5.6}) contributes to $\left|\det\Omega_{2}\right|^{1/2}$ exactly the Faddeev--Popov factor $\det\partial_{-}$. The remaining factor, $\left(\det\partial_{-}\right)^{5/2}$, comes from $\lambda^{2}$ and from the pairs $\left(A_{i},B_{i}\right)$, and plays the role of the Senjanovic determinant of the second-class constraints. The symplectic measure thus contains both factors, as discussed in Ref.~\cite{toms_faddeev-jackiw_2015}.

\section{Equivalence with Podolsky's theory}\label{sec:equivalence}

The field $B_{\mu}$ can also be integrated out. Integrating by parts the last term of (\ref{eq:1.1}), we have $\frac{a^{2}}{2}G_{\mu\nu}F^{\mu\nu}=a^{2}\partial_{\mu}B_{\nu}F^{\mu\nu}\rightarrow-a^{2}B_{\nu}\partial_{\mu}F^{\mu\nu}$. Thus $B_{\mu}$ appears without derivatives, and we may complete the square to effectively obtain
\begin{equation}
L=-\frac{1}{4}F_{\mu\nu}F^{\mu\nu}+\frac{a^{2}}{2}\,\partial_{\mu}F^{\mu\nu}\,\partial^{\lambda}F_{\lambda\nu}-\frac{a^{2}}{2}\left(B^{\nu}+\partial_{\mu}F^{\mu\nu}\right)\left(B_{\nu}+\partial^{\lambda}F_{\lambda\nu}\right).
\label{eq:7.16}
\end{equation}
The gauge condition does not involve $B_{\mu}$, so the shift $B^{\nu}\rightarrow B^{\nu}-\partial_{\mu}F^{\mu\nu}$, which has unit Jacobian, leaves a Gaussian integral independent of $A_{\mu}$. Thus, by redefining the normalization constant, we get
\begin{equation}
Z=N'\int\mathcal{D}A_{\mu}\;\delta[A_{-}]\;\exp\left\{ i\int d^{4}x\left[-\frac{1}{4}F_{\mu\nu}F^{\mu\nu}+\frac{a^{2}}{2}\,\partial_{\mu}F^{\mu\nu}\,\partial^{\lambda}F_{\lambda\nu}\right]\right\} \,,
\label{eq:7.17}
\end{equation}
and the standard action of Podolsky's theory \cite{podolsky_1942} appears in the exponent. The saddle point of the integral, $B^{\nu}=-\partial_{\mu}F^{\mu\nu}$, is the field equation (\ref{eq:02b}). The reduced model and Podolsky's theory therefore have the same generating functional in the null-plane gauge, also with a source coupled to $A_{\mu}$, which extends to the null-plane the quantum equivalence obtained in instant form \cite{thibes_reduced_order_2017,nogueira_reduction_2019}.

This equivalence concerns the correlation functions of $A_{\mu}$. It can also be verified without integrating over $B_{\mu}$. If we invert the full quadratic form of (\ref{eq:1.1}) in the fields $\left(A_{\mu},B_{\mu}\right)$, with $A_{-}=0$, the propagator of $A_{\mu}$ in momentum space is
\begin{equation}
\left\langle A_{\mu}A_{\nu}\right\rangle\left(k\right)=\frac{-i}{k^{2}\left(1-a^{2}k^{2}\right)}\left[\eta_{\mu\nu}-\frac{n_{\mu}k_{\nu}+n_{\nu}k_{\mu}}{n\cdot k}\right],\qquad n^{\mu}A_{\mu}\equiv A_{-},
\label{eq:7.18}
\end{equation}
where the $i0$ prescription is omitted. This is the propagator of Podolsky's theory in the same gauge. Equation (\ref{eq:7.18}) also agrees, up to conventions, with the light-front propagator obtained in Ref.~\cite{oliveira_2020} with the gauge condition $\left(1+a^{2}\square\right)A_{+}=0$. The operator $1+a^{2}\square$ is therefore not needed in the gauge condition. The scalar factor separates into the two modes,
\begin{equation}
\frac{1}{k^{2}\left(1-a^{2}k^{2}\right)}=\frac{1}{k^{2}}-\frac{1}{k^{2}-1/a^{2}},
\label{eq:7.19}
\end{equation}
with opposite residues. The brackets of Sec.~\ref{sec:gauge} show the same structure: the massless and massive modes contribute to $\left\{A_{i},A_{j}\right\}$ with $-\frac{1}{2}\delta_{ij}\left(1/\partial_{-}\right)$ and $+\frac{1}{2}\delta_{ij}\left(1/\partial_{-}\right)$, respectively, and the sum vanishes, in agreement with (\ref{eq:br}).

\section{Final remarks}\label{sec:final}

We have carried out the symplectic quantization of the Reduced Podolsky Model on the null-plane, from the constraint analysis to the path integral. The fundamental 1-form was read from the boundary term of the action, with no need to write the Lagrangian in a form linear in the velocities.  The main results are the following:
\begin{itemize}
    \item 
The zero modes of the presymplectic 2-form give two constraints, $\phi_{1}$ and $\phi_{2}$. After they are included, a single nontrivial zero mode remains. It generates the $U(1)$ transformations of all components of $A_{\mu}$, with that of $A_{+}$ carried by the multiplier $\lambda^{1}$. The canonical equations reproduce the Lagrangian field equations once the $\tau$-derivatives of the multipliers are absorbed into $A_{+}$ and $B_{+}$.

\item The condition $A_{-}=0$, with suitable boundary conditions, is sufficient to fix the gauge. This contrasts with the original higher-derivative model, whose null-plane gauge requires three conditions \cite{bertin_nullplane_gauge_2010}. The simplification comes from the reduction of order, since $B_{\mu}$ is gauge invariant, as already observed in instant form \cite{thibes_reduced_order_2017}.

\item The fundamental brackets make the particle content explicit. The combination $\mathcal{A}_{i}$ of Eq.~(\ref{eq:br-A}) has the brackets of the transverse Maxwell field, has vanishing brackets with $B_{-}$ and $B_{i}$, and satisfies $\square\mathcal{A}_{i}=0$. The five degrees of freedom thus separate into two massless and three massive modes, both in the brackets and in the field equations. The same brackets follow from Dirac's method with the constraints of Ref.~\cite{bertin_reduced-order_2024} and the condition $A_{-}=0$. Here they are obtained from the inverse of a single matrix, without classifying the constraints.

\item In the path integral, the measure is fixed by the symplectic determinant, which is field independent and proportional to $\left(\det\partial_{-}\right)^{7}$. Its square root contains both the Faddeev--Popov determinant and a factor $\left(\det\partial_{-}\right)^{5/2}$, associated with what Dirac's method would call second-class constraints.

\item The integration over the momenta gives the Lagrangian path integral with $\delta[A_{-}]$, and the integration over $B_{\mu}$ gives the path integral of Podolsky's theory in the same gauge. The two formulations therefore have the same correlation functions of $A_{\mu}$ on the null-plane. We confirmed this directly for the propagator, which agrees with the light-front result of Ref.~\cite{oliveira_2020} without the operator $1+a^{2}\square$ in the gauge condition.
\end{itemize}

Natural extensions of this work are the coupling to matter fields, the non-Abelian case and gauge conditions that involve $A_{+}$ or $\tau$-derivatives.

\section*{Acknowledgments}

RT acknowledges Conselho Nacional de Desenvolvimento Científico e Tecnológico (CNPq), grant number 305876/2026-0, for partial support.

\bibliographystyle{unsrttitlelink}
\bibliography{biblioteca}

\end{document}